\pdfoutput=1
\documentclass[12pt]{article}

\usepackage[T1]{fontenc}
\usepackage[margin=1in]{geometry}
\usepackage{amsmath}
\usepackage{graphicx}
\usepackage{xcolor}
\usepackage{tikz}
\usetikzlibrary{arrows.meta,positioning,fit,backgrounds}
\definecolor{cblue}{HTML}{3C5488}
\definecolor{cteal}{HTML}{00A087}
\definecolor{ccyan}{HTML}{4DBBD5}
\definecolor{cred}{HTML}{E64B35}
\definecolor{corange}{HTML}{E18727}
\definecolor{cpurple}{HTML}{7E6148}
\usepackage{authblk}
\usepackage[round]{natbib}
\defcitealias{imf2025china}{IMF 2025}  %
\usepackage{float}
\usepackage{placeins}
\usepackage[colorlinks=true, allcolors=blue]{hyperref}
\usepackage{xurl}  %

\title{An end-to-end framework for physical climate risk assessment}

\author[1,\textdagger]{Sujan Lamichhane}
\author[2]{Xiaojia Guo}
\author[3,*]{Shuai Wang}
\affil[1]{International Monetary Fund, Washington, D.C.}
\affil[2]{Robert H. Smith School of Business, University of Maryland, College Park, MD}
\affil[3]{Department of Geography and Spatial Sciences, University of Delaware, Newark, DE}
\affil[*]{Corresponding author: shwang@udel.edu}
\date{}

\begin{document}

\maketitle
\begingroup\renewcommand{\thefootnote}{\textdagger}\footnotetext{The views expressed in this paper are those of the authors and do not necessarily represent the views of the International Monetary Fund (IMF), its Executive Board, or IMF management.}\endgroup

\begin{abstract}
Central banks and financial supervisors increasingly need to assess how physical climate hazards affect the economy and the financial system. A full chain of risk assessment from climate hazards to financial risk metrics, however, is still rarely reported. Here we propose an end-to-end framework for physical climate risk assessment that links hazard, exposure, vulnerability, direct damage, economic output and credit risk, and in which every step can be refined or simplified. We demonstrate the framework with tropical cyclones in mainland China. We first generate a large set of synthetic tropical cyclone wind fields for the western North Pacific, driven by reanalysis data for the historical period and by ten climate models under three emission scenarios to 2100. We then combine the wind hazard with the exposure to estimate the damage of each cyclone, with Guangdong province as an example. The damage of each cyclone enters a stochastic model of provincial output. From the stochastic model we calculate the probability of a reduction in provincial output, and the probability of default (PD) of a representative firm as a measure of credit risk. It is found that cyclones already raise the probability of a reduction in provincial output in the historical period, and this probability rises further in the future periods under different emission scenarios. For credit risk, cyclone shocks considerably increase the upper tail risk of the PD. The framework provides a prototype of how a physical hazard can be carried through to financial risk metrics for a comprehensive physical climate risk assessment in the financial sector.
\end{abstract}

\clearpage
\section{Introduction}

Under the current and future climate, weather and climate hazards can cause losses that central banks, financial supervisors and financial institutions increasingly need to quantify \citep{ngfs2025,pitman2022}. A physical climate risk assessment estimates the probability and the size of such losses for a given region, set of assets or loan portfolio. The assessment conventionally combines three components: the hazard, the exposure and the vulnerability \citep{reisinger2020,aznar2019,ward2020}. The three components together give the direct damage to physical assets. Direct damage alone, however, is insufficient for a full-fledged financial risk analysis where implications of climate hazards need to be quantified for a range of applications. A financial user needs the consequence of the damage at the macroeconomic level, such as the loss of regional economic output, and at the microeconomic level, such as the probability that borrowers default, and needs both consequences at a granularity that matches regional economies and loan portfolios. Generally accepted models of financial credit risk that account for physical hazards are not yet available \citep{pozdyshev2025}.

Existing studies cover different parts of this assessment chain. The steps from hazard, exposure and vulnerability to direct damage are well developed \citep[e.g.,][]{meiler2025}. Other studies carry the damage from floods, storms and tropical cyclones to financial consequences for individual corporates and investors, such as the probability of default (PD), the value of bonds and equity, and the losses of investor portfolios \citep{mandel2025,bressan2024,kerkhofs2025}. However, these studies do not include the effect of the hazard on the output of a regional economy, and do not further connect the regional output to financial credit risk.

A recent technical note of the International Monetary Fund \citeyearpar[hereafter IMF 2025]{imf2025china} carried a physical risk assessment through to corporate credit risk for provinces of China, with the hazard represented by wind speeds and flood depths at fixed return periods. Hazard levels at fixed return periods describe each location separately and do not identify the events behind them, so the number, the timing and the spatial extent of the shocks to output are not taken directly from individual hazard events. With individual events, these characteristics all come from the simulated hazard and carry through to the financial credit risk. To our knowledge, no peer-reviewed study follows individual physically simulated events through exposure and vulnerability to regional output and then to financial credit risk in a probabilistic manner, with the result of every step reported.

The modeled damage, and with it the credit risk assessed at the end of the chain, depends on the methods chosen at the earlier steps, such as the synthetic track model \citep{meiler2022} and the damage function \citep{meiler2023,kropf2022,eberenz2021}. A complete chain with every step reported makes the final change in financial credit risk traceable to the hazard, the damage and the loss of output that lead to it. Such a chain also lets decisions at different levels, for example on protection against damage and on the pricing of credit risk, rest on one consistent assessment.

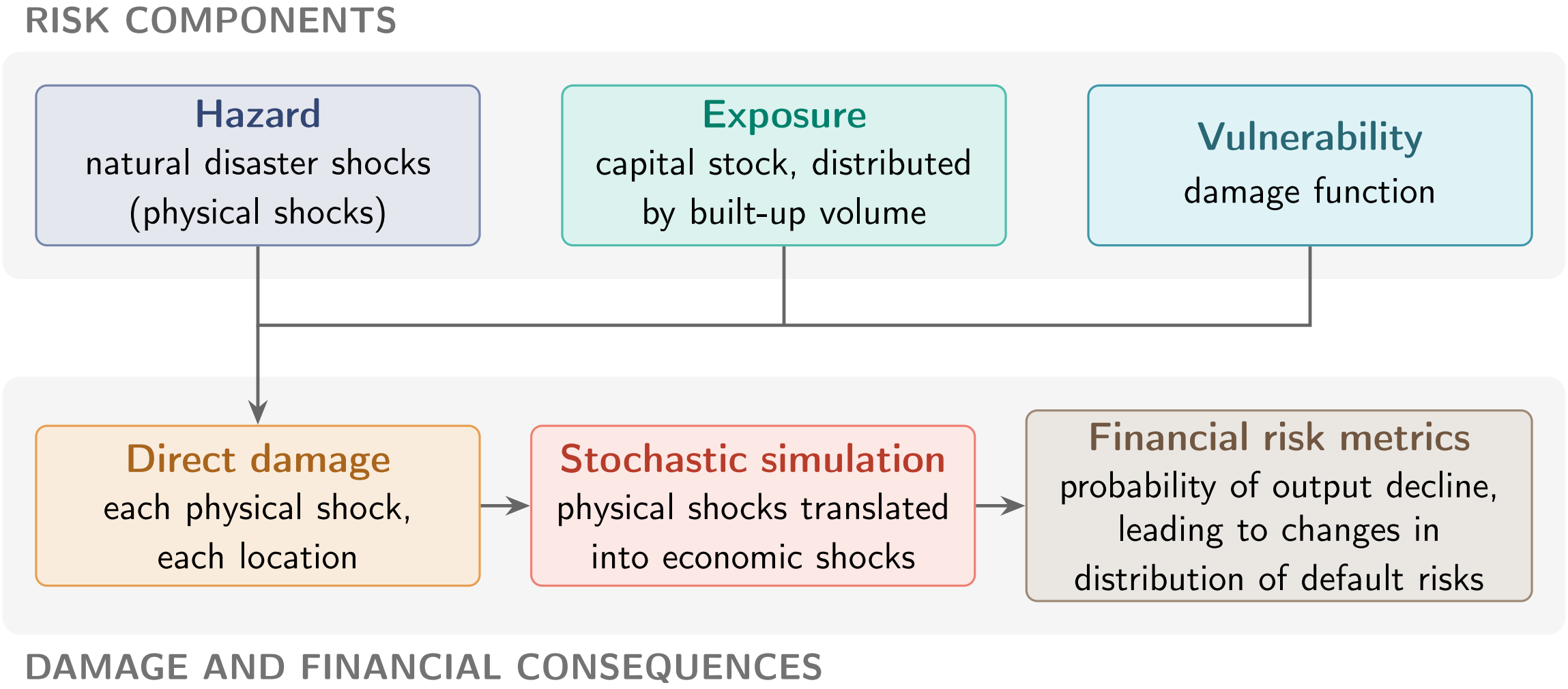
\begin{figure}[H]
\centering
\begin{tikzpicture}[
  font=\sffamily\small,
  box/.style={rectangle, rounded corners=3pt, minimum width=4.3cm, minimum height=1.55cm, text width=4.0cm, align=center, line width=0.6pt, inner sep=3pt},
  flow/.style={-{Stealth[length=2.4mm,width=1.9mm]}, line width=0.9pt, draw=black!60},
  panel/.style={rounded corners=5pt, inner sep=9pt},
  plabel/.style={font=\sffamily\footnotesize\bfseries, text=black!55}]
\node[box, fill=cblue!14, draw=cblue!70] (haz) at (-5.1,0) {{\bfseries\color{cblue!85!black}Hazard}\\[1pt]{\footnotesize natural disaster shocks\\(physical shocks)}};
\node[box, fill=cteal!14, draw=cteal!70] (exp) at (0,0) {{\bfseries\color{cteal!80!black}Exposure}\\[1pt]{\footnotesize capital stock, distributed\\by built-up volume}};
\node[box, fill=ccyan!18, draw=ccyan!80!black] (vul) at (5.1,0) {{\bfseries\color{ccyan!55!black}Vulnerability}\\[1pt]{\footnotesize damage function}};
\node[box, fill=corange!16, draw=corange!80] (dam) at (-5.1,-3.3) {{\bfseries\color{corange!75!black}Direct damage}\\[1pt]{\footnotesize each physical shock,\\each location}};
\node[box, fill=cred!13, draw=cred!70] (sim) at (-0.3,-3.3) {{\bfseries\color{cred!80!black}Stochastic simulation}\\[1pt]{\footnotesize physical shocks translated\\into economic shocks}};
\node[box, minimum width=4.9cm, text width=4.6cm, fill=cpurple!16, draw=cpurple!75] (met) at (4.8,-3.3) {{\bfseries\color{cpurple!90!black}Financial risk metrics}\\[1pt]{\footnotesize probability of output decline,\\leading to changes in\\distribution of default risks}};
\coordinate (bus) at (0,-1.55);
\draw[line width=0.9pt, draw=black!60] (haz.south) -- (haz.south |- bus) -- (vul.south |- bus) -- (vul.south);
\draw[line width=0.9pt, draw=black!60] (exp.south) -- (exp.south |- bus);
\draw[flow] (dam.north |- bus) -- (dam.north);
\draw[flow] (dam.east) -- (sim.west);
\draw[flow] (sim.east) -- (met.west);
\begin{scope}[on background layer]
\node[panel, fill=black!4, fit=(haz)(exp)(vul)] (p1) {};
\node[panel, fill=black!4, fit=(dam)(sim)(met)] (p2) {};
\end{scope}
\node[plabel, anchor=south west] at ([xshift=2pt,yshift=1pt]p1.north west) {RISK COMPONENTS};
\node[plabel, anchor=north west] at ([xshift=2pt,yshift=-1pt]p2.south west) {DAMAGE AND FINANCIAL CONSEQUENCES};
\end{tikzpicture}
\caption{Key components of the end-to-end framework for physical climate risk assessment.}
\label{fig:framework}
\end{figure}

Here we propose an end-to-end framework for physical climate risk assessment and demonstrate the framework with tropical cyclones in mainland China. The framework has two parts and six steps (Figure~\ref{fig:framework}). The first part follows the conventional estimate of direct damage from the three risk components (hazard, exposure and vulnerability). The second part takes the direct damage as input. A stochastic simulation translates the direct damage into the change of the aggregate economic output of a region under climate shocks, and the simulated output finally gives the impact of climate shocks on financial risk metrics.

\section{Data and methods}

\subsection{Tropical cyclone wind hazard, exposure and vulnerability}
\label{sec:hazard}

We generate synthetic tropical cyclones for the western North Pacific with the downscaling model of \citet{lin2023}, which produces 2,000 synthetic cyclones for every year. For the current climate, the environmental fields that drive the model come from the ERA5 reanalysis \citep{hersbach2020}. For the historical and future climate, the environmental fields are taken from ten models of the Coupled Model Intercomparison Project Phase 6 \citep[CMIP6;][]{eyring2016}, with the historical experiment and the SSP2-4.5, SSP3-7.0 and SSP5-8.5 scenarios. We group the years into three periods of 40 years: the historical period 1981--2020, the near future 2021--2060 and the far future 2061--2100. We correct the frequency and the intensity of the synthetic cyclones of each climate model against the cyclones driven by ERA5, following \citet{gori2022}. For every synthetic cyclone we then reconstruct the surface wind field with a spatial resolution of 300~arcsec (about 10~km) over mainland China, following \citet{wang2022}. More details are given in the Supplementary Materials (Text S1).

The exposure is the capital stock of a province. We use the built-up volume, i.e., the total volume of the buildings in a grid cell, to describe the spatial distribution of the exposure within the province. We take the built-up volume of 2020 from the Global Human Settlement Layer \citep{pesaresi2024} and aggregate the data from 30~arcsec to 300~arcsec to match the resolution of the wind field. We assume that machinery, equipment and other fixed assets are distributed like the buildings and are damaged at the same rate. The total value of the capital stock is not needed, since all calculations in the following analysis are based on the spatial shares of the capital stock.

Vulnerability is the fraction of the assets in a grid cell that a given wind speed destroys. We use the function of \citet{emanuel2011},
\begin{equation}
d(v) = \frac{v_n^3}{1 + v_n^3}, \qquad v_n = \frac{\max(v - v_\mathrm{thresh},\, 0)}{v_\mathrm{half} - v_\mathrm{thresh}},
\end{equation}
where $v$ is the highest wind speed that the cyclone brings to the grid cell, $v_\mathrm{thresh}$ is the wind speed below which no damage occurs, and $v_\mathrm{half}$ is the wind speed at which half of the assets are destroyed. We set $v_\mathrm{thresh} = 25.7$~m~s$^{-1}$, as proposed by \citet{emanuel2011}, and $v_\mathrm{half} = 74.7$~m~s$^{-1}$, the default value of \citet{eberenz2021}. The values of $v_\mathrm{half}$ that \citet{eberenz2021} calibrated for individual regions are not used here, since the exposure considered in this study is different from theirs. We define the damage rate $D$ of a cyclone in a province as the mean of $d(v)$ over the grid cells of the province, weighted by the built-up volume of each grid cell. The damage rate is the input to the stochastic simulation.

\subsection{Stochastic simulation of provincial output}
\label{sec:sim}

We simulate the evolution of the economic output of a province with a stochastic model. Output is a general measure of the economic activity of the province. The output $Y_i$ of province $i$ at time $t$ follows a geometric Brownian motion with jumps \citepalias{imf2025china},
\begin{equation}
\frac{dY_i(t)}{Y_i(t)} = \theta_i\,dt + \sigma_i\,dW_i(t) + dJ_i(t) ,
\end{equation}
where $\theta_i$ is the average growth rate of the output, $\sigma_i$ is the volatility of standard Brownian motion  $W_i(t)$, and $J_i(t)$ is the jump process that accumulates the impacts of cyclones. The Brownian motion represents the ordinary economic fluctuations. We assume that output is proportional to the capital stock. The damage rate $D$ of a cyclone in province $i$ then gives the change of the jump process at the time of the cyclone, $dJ_i(t) = -D$. We use Guangdong as the example for the simulation and for the financial risk metrics. We set $\theta_i$ to the growth of the nominal gross domestic product (GDP) of Guangdong in 2022, which is 3.77\% a year, and we set $\sigma_i$ to the standard deviation of the yearly growth of the GDP of Guangdong from 2004 to 2023, which is 4.71\%.

The simulation runs in monthly steps over five years. In each simulated year, the number of cyclones that cause damage in mainland China is drawn from a Poisson distribution. The mean of the distribution is the sum of the annual rates of these cyclones in a year (see Text S1 for details), which is about four in the historical period. These cyclones are then drawn at random from the synthetic cyclones of one climate model, scenario and period (historical period, near future or far future), in proportion to their annual rates, and each cyclone acts in the calendar month in which it occurs. For each climate model, scenario and period we simulate 20,000 paths of output.

The simulation is a stress test of the present-day economy. The output starts at ``100'', an index value without a unit, and the exposure, the growth rate and the volatility are held fixed, so that only the cyclones change from one simulation to another. A result for the far future therefore shows how the present-day economy would change over five years under the cyclones of the far future, and is not a forecast of the economy in the far future.

More details are given in the Supplementary Materials (Text S2).

\subsection{Financial risk metrics}
\label{sec:metrics}

We calculate two financial risk metrics from the simulated output paths of Guangdong. The first metric is the probability of a decline in output, i.e., the share of the 20,000 paths on which the output at the end of the five years is below the starting output by more than a threshold. The threshold in this study is set to 100 basis points, or 1\%.

The second metric is the PD of a representative corporate/firm (hereafter used interchangeably) of the province, which is the probability that the corporate defaults within the next year. The representative firm is described by its equity $X(t)$, which evolves as \citepalias{imf2025china}:
\begin{equation}
\label{eq:equity}
dX(t) = (\mu M_t - \eta) dt + \sigma_f\ dW_f(t) 
\end{equation}
where $\mu$ is its initial annual income, $\eta$ is its annual interest and dividend payments, and $\sigma_f$ is the volatility of the equity reflecting firm's idiosyncratic risk given by Brownian motion $W_f(t)$. $M_t$ is the factor by which the income of the firm at time $t$ has changed from its initial value, conditional on the climate-shock driven impact on the output. $M_t$ is the product of the monthly factors up to time $t$, $M_t = \prod (1 + \beta\,\Delta \ln Y_i)$, where $\Delta \ln Y_i$ is the change of the logarithm of the output in a month and $\beta$ is the multiplier from the output to the income (Texts S2 and S3). The multiplier follows IMF \citeyearpar{imf2025china} with $\beta = 1.68$.

Default means that the corporate can no longer meet its payment obligations. In the model, the corporate defaults when its equity falls below a threshold $X^*\geq 0$, such that $\mathrm{PD}_t = \mathrm{Probability}\,(X(T)\leq X^*)$. The threshold $X^*$ is typically set at zero, which is also the value used in the current analysis. The closed-form solution of Equation~\ref{eq:equity} for the PD over a period $(T-t)$, conditional on the climate shock, is given by: 
\begin{equation}
\label{eq:pd}
\mathrm{PD}_t = \Phi\!\left(\,\frac{X^* - (\mu M_t - \eta)(T-t) - X(t) }{\sigma_f \sqrt{(T-t)} }\right)
\end{equation}
where $\Phi$ is the standard normal distribution function. We evaluate the PD on every path at the end of each simulated year such that $(T-t)=1$ year, consistent with standard 1-year ahead PD commonly used in practice.

We set the starting equity $X_0$, $\mu$ and $\eta$ from the annual financial statements for 2022 of over 700 non-financial firms of Guangdong. The three parameters are means over these firms, weighted by total assets and scaled by the largest equity, which gives $X_0 = 0.534$, $\mu = 0.070$ and $\eta = 0.034$. The starting PD is the mean PD of the corporates of Guangdong in 2022 \citep{cri2026}, which is 108 basis points. We solve for $\sigma_f$ so that the PD of the corporate at the start equals the starting PD, which gives $\sigma_f = 0.248$. Every path of output gives one PD at the end of each year. For each period and scenario we pool the PDs of the 20,000 paths of output of each of the ten climate models, so that every climate model has the same weight.

More details are given in the Supplementary Materials (Text S3).

\section{Results}

\subsection{Wind hazard}

\begin{figure}[!htbp]
\centering
\includegraphics[width=\textwidth]{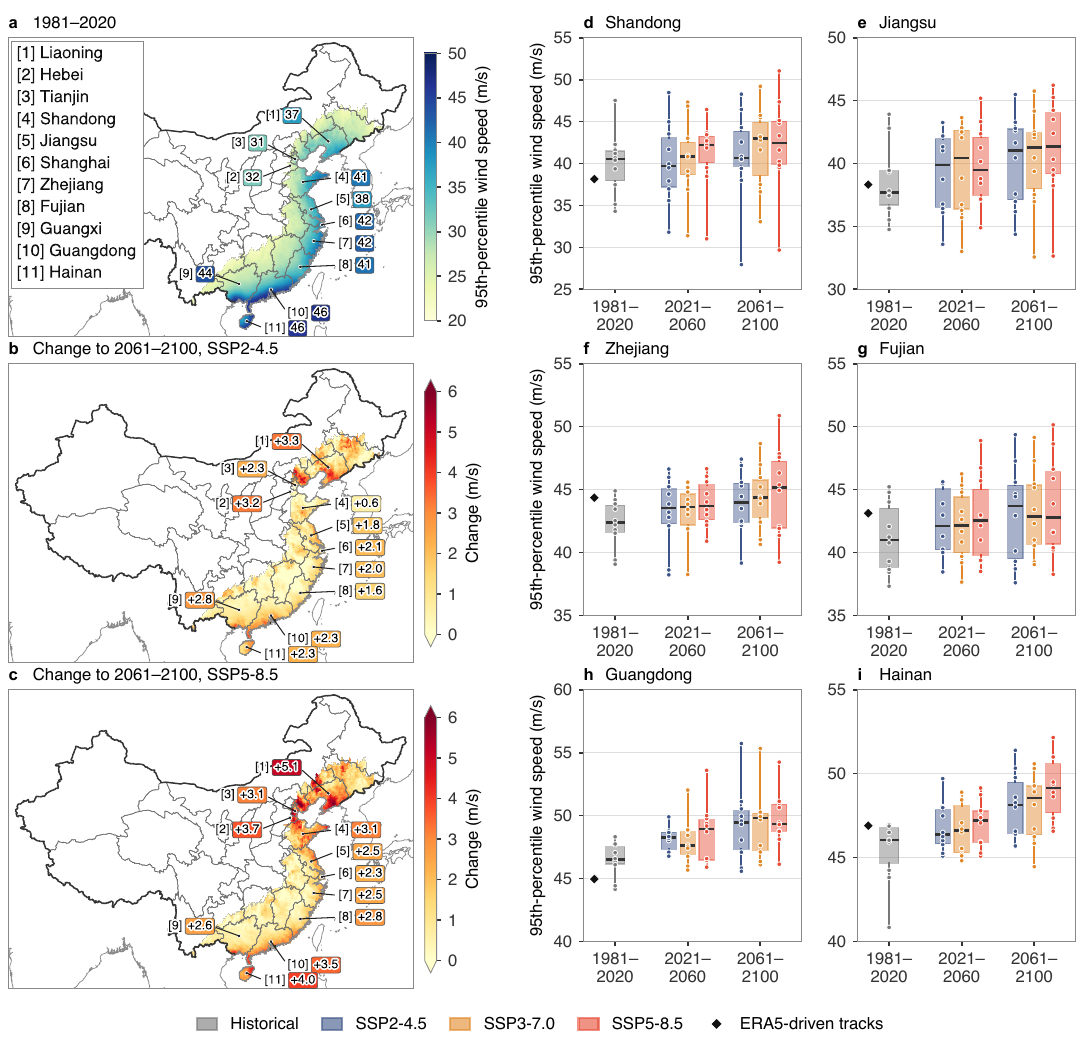}
\caption{The extreme wind speed of tropical cyclones. (a) The 95th-percentile wind speed in every grid cell for 1981--2020. (b, c) Change from 1981--2020 to 2061--2100 under SSP2-4.5 (b) and SSP5-8.5 (c). The maps show the median of the ten climate models. (d--i) The provincial extreme wind speed in six coastal provinces for 1981--2020 and for 2021--2060 and 2061--2100 under the three scenarios. Each dot is one climate model, each box spans the interquartile range of the ten climate models with the median denoted by a black line, and the whiskers reach the lowest and the highest climate model. The diamond marks the tracks driven by ERA5 for 1981--2020.}
\label{fig:hazard}
\end{figure}

Figure~\ref{fig:hazard}a shows the 95th-percentile wind speed in every grid cell for the historical period, as the median of the ten CMIP6 models, and Figures~\ref{fig:hazard}b and~\ref{fig:hazard}c show the change to the far future under SSP2-4.5 and SSP5-8.5. For each province, we take the 95th percentile of the 95th-percentile wind speed over the grid cells of the province and call this value the provincial extreme wind speed (Figures~\ref{fig:hazard}d--\ref{fig:hazard}i). For the historical period, the provincial extreme wind speed of the tracks driven by ERA5 lies within the range of the ten climate models in all eleven coastal provinces. The provincial extreme wind speed is highest in Guangdong and Hainan, with 46~m~s$^{-1}$. By the far future, the provincial extreme wind speed increases in all eleven provinces under both scenarios, and the increase is larger under SSP5-8.5 in every province except Guangxi. Large increases also appear in the north, up to 5.1~m~s$^{-1}$ in Liaoning under SSP5-8.5, consistent with the projected poleward migration of the latitude at which cyclones in the western North Pacific reach their maximum intensity \citep{knutson2020}.

However, the provincial extreme wind speed of a single climate model does not always increase with time or with the level of emissions (Figures~\ref{fig:hazard}d--\ref{fig:hazard}i). Under SSP5-8.5, the provincial extreme wind speed rises both from the historical period to the near future and from the near future to the far future in only about two thirds of the combinations of province and climate model. SSP5-8.5 gives the highest provincial extreme wind speed of the three scenarios in about 60\% of the combinations. A possible reason is that the response of regional cyclone activity depends on the changes in the regional circulation and in the pattern of sea surface temperature, which differ between climate models \citep{knutson2020,sobel2023}. Other properties of synthetic cyclones, such as track characteristics and frequency, also do not always change monotonically with the level of emissions \citep{garner2024,fosu2024}.

\subsection{Expected annual damage}

\begin{figure}[!htbp]
\centering
\includegraphics[width=\textwidth]{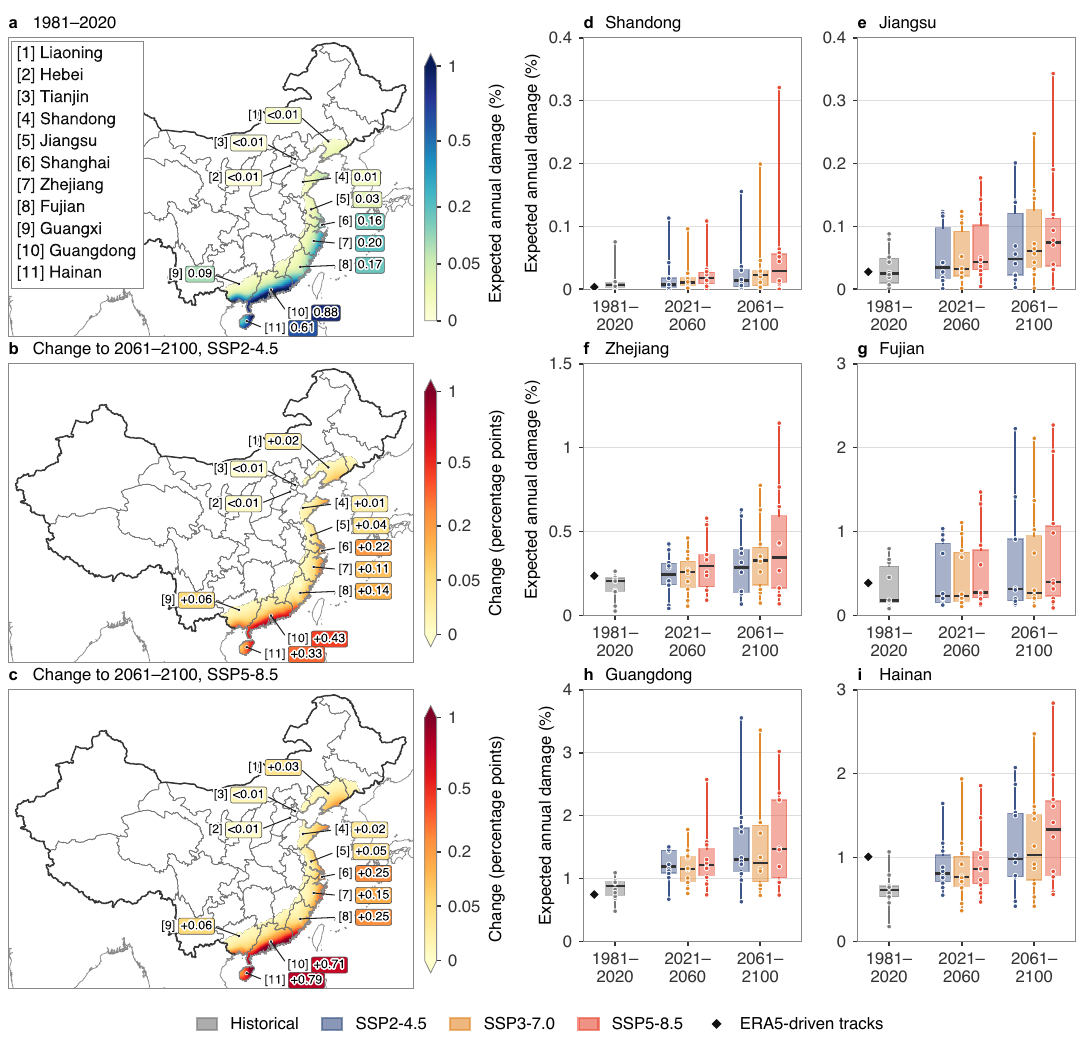}
\caption{Expected annual damage, measured as a percentage of the capital stock. (a) Expected annual damage in every grid cell for 1981--2020. (b, c) Change from 1981--2020 to 2061--2100 under SSP2-4.5 (b) and SSP5-8.5 (c), in percentage points. The maps show the median of the ten climate models on a square-root color scale. (d--i) Expected annual damage in six coastal provinces, with the same layout and symbols as Figures~\ref{fig:hazard}d--\ref{fig:hazard}i.}
\label{fig:damage}
\end{figure}

Figure~\ref{fig:damage}a shows the expected annual damage in every grid cell for the historical period, as the median of the ten CMIP6 models, and Figures~\ref{fig:damage}b and~\ref{fig:damage}c show the change to the far future under SSP2-4.5 and SSP5-8.5. For the historical period, the expected annual damage of the tracks driven by ERA5 lies within the range of the ten climate models in all eleven coastal provinces (Figures~\ref{fig:damage}d--\ref{fig:damage}i). The expected annual damage is highest in a narrow strip along the coast of Guangdong and Hainan. The damage differs far more between provinces than the provincial extreme wind speed after considering the distribution of the capital stock. By the far future, the expected annual damage increases under both scenarios in every province except Hebei and Tianjin, where the expected annual damage stays close to zero. Guangdong keeps the highest expected annual damage, about 1.5\% in the far future under SSP5-8.5.

The spread between the climate models is wider for the damage than for the wind (Figures~\ref{fig:damage}d--\ref{fig:damage}i). For Guangdong in the far future under SSP5-8.5, the expected annual damage ranges from 0.7\% to 3.0\% across the ten climate models. Like the wind, the damage of a single climate model does not always increase with time or with the level of emissions. Under SSP5-8.5, the damage increases both from the historical period to the near future and from the near future to the far future in only about 70\% of the combinations of province and climate model. The damage depends on the frequency of cyclones as well as on their intensity, and the two can respond to warming in opposite directions \citep{qiu2025}.

\subsection{Impact of climate shocks on economic output}

\begin{figure}[!htbp]
\centering
\includegraphics[width=\textwidth]{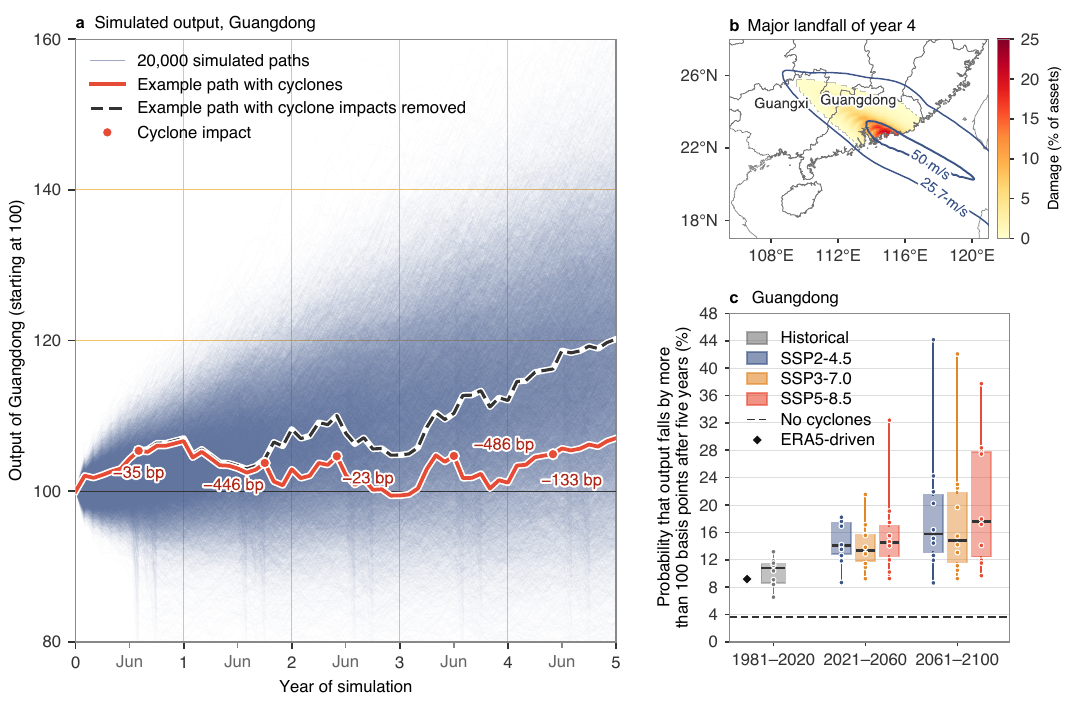}
\caption{Simulated output of Guangdong and the probability of a fall in output over five years. (a) The 20,000 simulated five-year paths of output, with cyclones drawn from the tracks driven by ERA5 for 1981--2020. The red line is one example path, and the dashed line is the same path with the cyclone impacts removed. Each dot marks one cyclone that reduces the output by at least 20 basis points (bp). The example path has 20 further cyclones with smaller losses. (b) The cyclone of the fourth year on the example path. The colors show the damage in every grid cell, and the contours show where the highest wind speed of the cyclone reaches 25.7~m~s$^{-1}$ and 50~m~s$^{-1}$. (c) Probability that output at the end of the five years is more than 100 basis points (1\%) below the starting output. Each dot is one climate model, each box spans the interquartile range of the ten climate models with the median as a line, and the whiskers reach the lowest and the highest climate model. The dashed line is the probability without cyclones, and the diamond marks the tracks driven by ERA5 for 1981--2020.}
\label{fig:sim}
\end{figure}

Figure~\ref{fig:sim}a shows the 20,000 simulated five-year paths of the output of Guangdong, with cyclones drawn from the tracks driven by ERA5 for the historical period. One path is highlighted as an example. On the example path a cyclone reduces the output by 446 basis points in the second year, and another cyclone causes a loss of 486 basis points in the fourth year. In each of the other three years one cyclone lowers the output by between 23 and 133 basis points. Without the cyclone impacts, the output on the same path would be about 12\% higher at the end of the five years (120 against 107, from the starting value of ``100'').

Figure~\ref{fig:sim}b shows the cyclone of the fourth year on the example path. The wind speed exceeds 25.7~m~s$^{-1}$, the wind speed at which damage begins in the damage function, in most of Guangdong and in the east of Guangxi, and exceeds 50~m~s$^{-1}$ near the landfall location. The damage reaches above 20\% of the assets near the landfall location and decreases along the track inland. The damage rate $D$ of the cyclone is 486 basis points of the capital stock of Guangdong and 10 basis points of the capital stock of Guangxi. The example path shown in Figures~\ref{fig:sim}a and~\ref{fig:sim}b was chosen for illustration. Each of the 20,000 simulated paths has its own number of landfalls in each year and its own cyclone losses, and most paths have smaller cyclone losses than the example path.

Figure~\ref{fig:sim}c shows the probability that the output of Guangdong at the end of the five years is more than 100 basis points below the starting output. Without cyclones the output of Guangdong grows by 377 basis points a year on average (set by $\theta_i = 3.77\%$, see Section~\ref{sec:sim}), and the probability of a reduction in output by more than 100 basis points is 3.6\%. When the cyclones of the historical period are included, the probability of a reduction in output by more than 100 basis points rises to 10.8\% for the median of the ten climate models, with a range from 6.5\% to 13.2\%. The cyclones of the historical period can therefore raise the probability of a reduction in output over five years, as defined in this study, to about three times the value without cyclones. 

The probability of output decline rises further with the cyclones of the future periods. In the near future the median probability is 14.1\% under SSP2-4.5, 13.4\% under SSP3-7.0 and 14.5\% under SSP5-8.5. In the far future the median probability is 15.8\% under SSP2-4.5, 14.8\% under SSP3-7.0 and 17.6\% under SSP5-8.5. The probability of output decline therefore rises from the historical period to the near future and again to the far future under each of the three scenarios.

\subsection{Impact on credit risk}

\begin{figure}[!htbp]
\centering
\includegraphics[width=\textwidth]{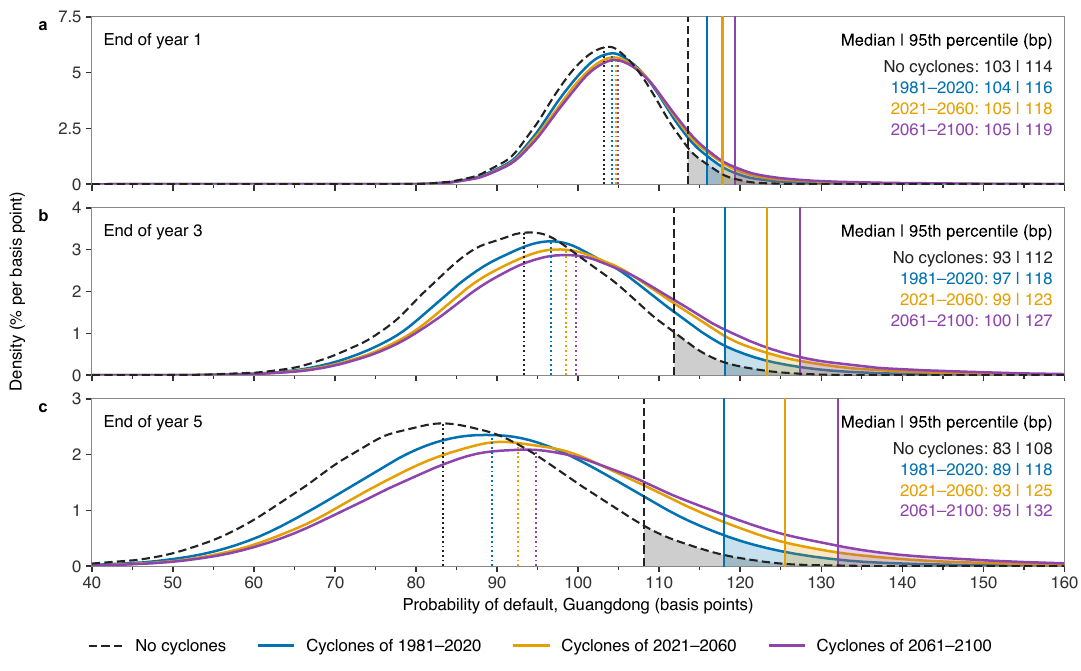}
\caption{Probability of default (PD) of the representative corporate of Guangdong under SSP5-8.5. Distribution of the PD over the simulated paths at the end of the first (a), third (b) and fifth (c) year, without cyclones (dashed black line) and with the cyclones of 1981--2020 (blue), 2021--2060 (orange) and 2061--2100 (purple). The paths of the ten climate models are pooled. In each panel, the dotted vertical lines mark the median of each distribution and the full-height vertical lines mark the 95th percentile, above which each distribution is shaded. Both values are listed in each panel in basis points (bp, where 100 basis points are 1\%).}
\label{fig:pd}
\end{figure}

Figure~\ref{fig:pd} shows the distribution of the PD of the representative firm of Guangdong at the end of the first year (Figure~\ref{fig:pd}a), the third year (Figure~\ref{fig:pd}b) and the fifth year (Figure~\ref{fig:pd}c). As introduced in Section~\ref{sec:metrics}, the PD is the probability that the corporate defaults within the next year. Each distribution is built from the paths of the stochastic simulation of output, 20,000 for each climate model, with one PD on every path, and the paths of the ten climate models are pooled. We use scenario SSP5-8.5 in Figure~\ref{fig:pd} as the strongest test of the corporate risks.

The median PD decreases from year to year in every case, without cyclones and with the cyclones of each of the three periods (Figures~\ref{fig:pd}a--\ref{fig:pd}c). The decrease is determined by the setup of the PD calculation. In Equation~\ref{eq:pd}, only the income of the firm changes with time, following the output of the province, while all other balance sheet properties are held fixed. Output grows at the average rate $\theta_i$, so the income rises and the firm becomes safer on most paths. The decrease of the median PD is therefore a feature of this setup.

It is interesting to observe an opposite behavior in the upper tail of the distribution of the PD (Figure~\ref{fig:pd}). We describe the upper tail by the 95th percentile of the PD, which is the PD that is exceeded on 5\% of the paths. Without cyclones the 95th percentile decreases from year to year, as the median does. With the cyclones of the historical period the 95th percentile changes little over the five years. With the cyclones of the far future the 95th percentile rises from year to year. The same corporate in the same economy therefore sees its tail risk stay almost unchanged under the cyclones of the historical period (blue in Figure~\ref{fig:pd}) and rise considerably under the cyclones of the far future with high emissions (purple in Figure~\ref{fig:pd}). This contrast is mainly due to the cumulative losses from cyclones on the least favorable paths, which are larger with the cyclones of the far future than with the cyclones of the historical period.

\FloatBarrier
\section{Discussion and conclusions}

In this study we present an end-to-end framework for physical climate risk assessment, demonstrated with tropical cyclones in mainland China. The framework goes from the physical hazard to information that the financial regulators, supervisors, and institutions can use. It uses the damage of each single cyclone and combines these cyclone shocks with a Brownian motion for output growth at an aggregated level. Output is then translated into credit risk with a structural model of default in the tradition of \citet{merton1974}. Earlier studies linked the damage of synthetic cyclones directly to default risk \citep{mandel2025} and linked asset-level hazards to financial losses \citep{bressan2024,kerkhofs2025}. The main contribution of this study is the complete chain from the climate model to the financial risk metrics, with the execution and result of every intermediate step reported, so that every intermediate step can be refined or simplified depending on specific application. We used the framework to show how climate disasters can raise the probability of economic tail risks. We found that tropical cyclones considerably increase the probability of tail credit risk.

The framework proposed here addresses a need that has grown in recent years. Central banks and financial supervisors increasingly rely on assessments of physical climate risk to judge the consequences for the economy and for financial stability \citep{ngfs2025}. Obtaining PDs opens the door to a wide range of immediate applications. Banks and other investors can use these metrics to assess credit loss provisions and market risks in portfolios of bonds and other debt instruments issued by corporates or local governments exposed to climate disasters. Financial regulators and supervisors can use them to gain quantitative insights into the resilience of the financial sector under different climate severities, for example in top-down stress testing. The PD can also be translated into a credit spread through the loss given default, which links the assessment to the cost of funding. Given its probabilistic nature, the framework can be further extended to short-term liquidity risk, for example through the higher funding costs of exposed corporates and local governments.

It should be noted that in this study wind represents all hazards of a tropical cyclone and the wind damage function is not calibrated \citep{eberenz2021}, which may give a damage above the reported losses in China \citep{tan2021}. The simulation also includes no reconstruction or catch-up after a cyclone, so the size of the financial risk metrics should be read as a stress test. Nevertheless, the framework provides a prototype of how an end-to-end assessment of physical climate risk can be carried out, from the climate model to the financial risk metrics.

\section*{Data availability}

The ERA5 reanalysis was obtained from the Copernicus Climate Data Store (\url{https://cds.climate.copernicus.eu}). The CMIP6 simulations were downloaded from the Earth System Grid Federation (\url{https://esgf-node.ornl.gov/search}). The IBTrACS record is distributed by the NOAA National Centers for Environmental Information (\url{https://doi.org/10.25921/82ty-9e16}). The GHS-BUILT-V built-up volume is published by the Joint Research Centre of the European Commission (\url{https://doi.org/10.2905/AB2F107A-03CD-47A3-85E5-139D8EC63283}). The corporate data was sourced from DataStream (\url{https://www.lseg.com/data-analytics}), which gathers financial statement data of individual firms. The PD was sourced from the Credit Research Initiative of the National University of Singapore (\url{https://nuscri.org}) and merged with the corporate data based on a common firm identifier (ISIN). While the raw data cannot be distributed, the processed final data is made available along with the codes. The data and code used directly to generate the results are deposited in a public repository and can be accessed via \url{https://doi.org/10.5281/zenodo.25724298}.

\clearpage
\setcounter{equation}{0}\setcounter{figure}{0}\setcounter{table}{0}
\renewcommand{\figurename}{Supplementary Figure}
\renewcommand{\theequation}{S\arabic{equation}}
\renewcommand{\thetable}{S\arabic{table}}
\renewcommand{\theHequation}{S\arabic{equation}}
\begin{center}
{\LARGE Supplementary Materials for\\[4pt]``An end-to-end framework for physical climate risk assessment''\par}
\vspace{1.5em}
{\large Sujan Lamichhane, Xiaojia Guo, Shuai Wang\par}
\end{center}

\vspace{3\baselineskip}
\noindent This supplementary material includes Text S1 to Text S3.

\clearpage

\noindent\textbf{Text S1: Tropical cyclone wind hazard}
\smallskip

We generate synthetic tropical cyclones with the open-source, physics-based downscaling model of \citet{lin2023}. The model places tropical cyclone seeds, which are weak vortices, at random in space and time, moves each seed with the large-scale winds, and computes the intensity of each seed from the large-scale environment. We run the track model for the western North Pacific with two kinds of environmental fields. For the current climate, the environmental fields come from the ERA5 reanalysis for 1980--2024 \citep{hersbach2020}. For the historical and future climate, the environmental fields come from ten models of the Coupled Model Intercomparison Project Phase 6 \citep[CMIP6;][]{eyring2016}: CanESM5, CESM2, CNRM-CM6-1, EC-Earth3, FGOALS-g3, IPSL-CM6A-LR, MIROC6, MPI-ESM1-2-HR, MRI-ESM2-0 and UKESM1-0-LL. Every climate model in the set provides all three scenarios. For each climate model we use one ensemble member, the historical experiment for 1980--2014, and the SSP2-4.5, SSP3-7.0 and SSP5-8.5 experiments for 2015--2100.

The track model produces $N = 2{,}000$ synthetic cyclones for every year, with the position and the maximum wind speed of each cyclone saved every hour for up to 15 days. The 2,000 cyclones are a sample size and not the number of cyclones that occur in one year. Following \citet{lin2023}, the annual frequency of a year, $F$, is the survival rate of the seeds in that year multiplied by the annual number of seeds, which is the same in every year and is set from observations. For the tracks driven by ERA5, we set the annual number of seeds so that the mean annual frequency for 1980--2024 equals the observed mean number of western North Pacific cyclones per year that reach 35~knots in the IBTrACS record \citep{knapp2010}. For each climate model, we set the annual number of seeds in the same way for the historical run of 1980--2014 and use the same number for the scenario runs. The change in the annual frequency over time therefore comes only from the survival rate, under the assumption that the annual number of seeds does not change as the climate warms.

We group the years into three periods of 40 years: 1981--2020, 2021--2060 and 2061--2100. We refer to 1981--2020 as the historical period, to 2021--2060 as the near future and to 2061--2100 as the far future. For the climate models, the historical period combines the historical experiment for 1981--2014 with the SSP2-4.5 experiment for 2015--2020. The tracks driven by ERA5 for 1981--2020 represent the current climate.

The cyclones that a climate model produces near the coast of China can be more or less frequent and more or less intense than the cyclones driven by ERA5 in the same years. We correct both differences with the method of \citet{gori2022}, which leaves the wind of every cyclone unchanged and changes only how often each cyclone is drawn. The method needs one intensity value for each cyclone. We use the highest maximum wind speed of the cyclone while the center of the cyclone is within 200~km of one of the eleven coastal provinces of mainland China, and we call this value the coastal intensity.

The correction has three parts. First, the annual frequency of the cyclones of a climate model that pass within 200~km of the coastal provinces is multiplied by a frequency ratio, $\rho$. The frequency ratio is the number of cyclones per year that pass within 200~km of the coastal provinces in the tracks driven by ERA5, divided by the same number in the climate model, both for the historical period. A climate model that produces half as many such cyclones as the tracks driven by ERA5 has $\rho = 2$. Each climate model has one frequency ratio, which is also used for the near future and the far future. Second, the distribution of the coastal intensity is corrected by quantile delta mapping \citep{cannon2015}. In the historical period, the corrected quantile equals the quantile of the cyclones driven by ERA5. In the near future, the corrected quantile is the quantile of the cyclones driven by ERA5 in the historical period plus the change of the same quantile in the climate model from the historical period to the near future. The far future is treated in the same way, with the change from the historical period to the far future. The change that the climate model projects in each quantile is therefore kept. Third, each cyclone $k$ receives an intensity weight, $w_k$, equal to the ratio of the corrected probability density to the uncorrected probability density at the coastal intensity of the cyclone. \citet{gori2022} applied the correction separately at each location along a coast. We apply the correction once to each cyclone, based on the coastal intensity of the cyclone, so that a cyclone has the same intensity weight in every province. The correction assumes that the bias of a climate model, i.e., the difference in frequency and coastal intensity between the climate model and the cyclones driven by ERA5 in the historical period, is the same in the near future and the far future.

The quantities defined above give the annual rate of cyclone $k$,
\begin{equation}
r_k = \frac{F_k}{N}\,\rho\,w_k,
\end{equation}
where $F_k$ is the annual frequency $F$ of the year in which the cyclone occurs. The annual rate is the number of real cyclones per year that one synthetic cyclone stands for, and the sum of the annual rates over the 2,000 synthetic cyclones of a year is the number of cyclones in that year. We use the annual rate as the weight of each cyclone in all the statistics of the synthetic cyclones (Figures 2 and 3 of the main text) and when we draw cyclones from the synthetic tracks for the stochastic simulation (Figures 4 and 5 of the main text). The expected annual damage of a province in Figure 3 of the main text is the sum of the damage rates of the cyclones of a period, each multiplied by the annual rate of the cyclone, divided by the number of years in the period, i.e., the mean share of the capital stock of the province that cyclones destroy in one year.

For every synthetic cyclone we reconstruct the surface wind field following \citet{wang2022}, with the radial wind profile of \citet{chavas2015}. To the wind of the profile we add a background wind, which is 0.55 times the translation velocity of the cyclone rotated counter-clockwise by 20 degrees \citep{lin2012,wang2022}. The wind speed is the 1-minute sustained wind at a height of 10~m. The synthetic tracks do not include the radius of maximum wind, which the wind profile needs. We estimate the radius from the maximum wind speed and the latitude of the cyclone with the regression of \citet{knaff2007}. We compute the wind on a grid of 300~arcsec (about 10~km) that covers mainland China. Hong Kong, Macau and Taiwan are not included. For each cyclone and each grid cell we keep the highest wind speed during the lifetime of the cyclone. We refer to the resulting field as the footprint of the cyclone. The main analysis applies no additional reduction of the wind over land.

To describe the wind hazard in Figure 2 of the main text, we use the 95th-percentile wind speed of a grid cell, which is the 95th percentile of the footprint wind speed over all cyclones that bring a wind of at least 20~m~s$^{-1}$ to the grid cell, with each cyclone counted in proportion to its annual rate. The footprints store wind speeds of 20~m~s$^{-1}$ or more, so weaker winds do not enter the percentile. In the maps of Figures 2a--2c, a grid cell is shown only if such cyclones reach the grid cell in at least eight of the ten climate models. The 95th-percentile wind speed describes the strength of the strongest cyclones that reach a grid cell and does not depend on how often cyclones reach the grid cell. To compare provinces, the labels on the maps and the box plots of Figures 2d--2i show the provincial extreme wind speed, which is the 95th percentile of the 95th-percentile wind speed over the grid cells of a province.

\bigskip
\noindent\textbf{Text S2: Stochastic simulation of provincial output}
\smallskip

In the stochastic simulation, output means the overall economic activity of a province. We measure output with the nominal gross domestic product (GDP) of Guangdong, which the National Bureau of Statistics of China publishes every year, and we use the series from 2003 to 2023. The growth rate of the output is the change in the logarithm of the GDP from 2021 to 2022. The volatility is the standard deviation of the yearly changes in the logarithm of the GDP from 2004 to 2023. Other measures, such as industrial output or the total revenue of corporates, could be used in the same way.

We assume that output is proportional to the capital stock, $Y = A K$, where $Y$ is the output, $K$ is the capital stock and $A$ is the productivity. Productivity $A$ is assumed to be a constant. A cyclone that destroys 1\% of the capital stock therefore lowers the output by 1\%. The simplified production function was chosen to isolate the impact from direct damages but additional amplifications channels such as productivity shocks can also be included in the model. Capital is measured in effective units, i.e., by the output that the capital can produce. A loss of capital is therefore an immediate loss of output in the same proportion.

The cyclones of a simulated year are drawn as follows. One calendar year is drawn at random from the period (historical period, near future or far future). The number of cyclones is drawn from a Poisson distribution whose mean is the sum of the annual rates (Text S1) of the cyclones of that calendar year. This number of cyclones is then drawn from the cyclones of that calendar year in proportion to their annual rates, and each cyclone is placed in the calendar month in which the cyclone occurs in the track model.

We advance Equation 2 of the main text in monthly steps for the logarithm of the output, to which each step adds the growth term $(\theta_i - \sigma_i^2/2)/12$, the random term $\sigma_i \sqrt{1/12}\, z$, where $z$ is a standard normal random number, and $\ln(1 - D)$ for each cyclone of that month. The possibility of recovery is already built into the framework since the random process continues at the initial average growth rate of $\theta_i$.

We draw the 20,000 paths of the Brownian motion, which contain no cyclone shocks, once and use the same paths for every climate model, scenario and period. These paths alone form the case without cyclones. A difference between the results of any two cases, for example between the historical period and the far future, or between the case with cyclones and the case without cyclones, therefore comes only from the cyclones.

This climate-risk-augmented stochastic model is parsimonious yet robust. It belongs to the jump-diffusion class of models, which has been applied successfully across a wide variety of fields \citep{cont2004}. Brownian shocks capture uncertainty and expectations about the future evolution of output, while jumps represent independent climate driven shocks. Therefore, the framework generates the full distribution of provincial output impacts, reflecting the uncertainty in climate-related damages under different climate conditions. This allows output as well as all subsequent impacts derived from outputs, such as probabilities of default (PDs), to be quantified in a fully probabilistic manner.

\bigskip
\noindent\textbf{Text S3: Financial risk metrics}
\smallskip

The representative corporate of Guangdong has three parameters (Section 2.3 of the main text), which are the starting equity $X_0$, the annual income before interest and taxes $\mu$, and the annual interest and dividend payments $\eta$. We compute the three parameters from the annual financial statements for 2022 of over 700 corporates in four steps. First, we take five items from each financial statement, which are the equity, the income before interest and taxes, the interest expense, the dividends paid and the total assets, and we compute the payout ratio of each corporate as the dividends paid divided by the income. Second, we limit the equity, the income, the interest expense, the total assets and the payout ratio to the range between the 5th and 95th percentiles of each variable over these corporates, so that a few extreme values do not dominate the result. Third, we divide the equity, the income and the interest expense by the largest equity that remains after the second step, so that the parameters have no unit. Fourth, we take the mean of the equity, the income and the interest expense over these corporates, with the total assets of each corporate as the weight. The dividend payment of the representative corporate is its income multiplied by the mean payout ratio of these corporates, and $\eta$ is the sum of the interest expense and this dividend payment.

Climate shocks affect output which subsequently affect the sales/revenues of the firms in the region. This is the main channel of risk propagation considered in this paper. In the simulation, only the income of the representative corporate responds to the output of Guangdong. In each month, we multiply the income by $1 + \beta g$, where $g$ is the change of the logarithm of the output in that month and $\beta$ is the multiplier from the output of the province to the income of the corporate. With $\beta = 1.68$, a fall of 1\% in the output lowers the income of the corporate by 1.68\%. The factor $M_t$ in Section 2.3 of the main text is the product of these monthly factors from the start of the simulation to the time $t$. The income at the end of a simulated year therefore reflects every change of the output since the start of the simulation, including the loss from each cyclone.

The definition of default in this study is similar to that in the structural credit risk literature following \citet{merton1974} where default occurs given non-positive equity value in the future. A key difference is that our model mainly needs corporate balance sheet data without relying on market-based data. This feature makes it more appealing to various emerging and developing economies where a comprehensive financial market structure/data may be lacking. Nevertheless, both provide a forward-looking structural perspectives on corporate credit risks.

\end{document}